# HARDWARE AND SOFTWARE IMPLEMENTATION OF IMAGE SECURITY ALGORITHMS WITH AI–ML INTEGRATION: A COMPREHENSIVE SURVEY

POULOMI GHOSH[1]*, SUDIP GHOSH[1] AND HAFIZUR RAHAMAN[1]

*In the modern digital age, the transmission and storage of secure digital images are essential for digital communication networks, cloud computing, healthcare information systems, and the Internet of Things (IoT). Software-based encryption methods securely protect images with high computational efficiency and flexibility. Still, it can be slow due to operating system overhead, consume more power, and offer limited real-time performance. Hardware implementation with a software-developed algorithm provides FPGA acceleration to achieve higher throughput, lower latency, and improved resource efficiency in power consumption, area utilization, and processing speed, with AI-ML integrated security to better protect images, including automated Adaptive Encryption, smart authentication, and anomaly detection. In this paper, an extensive overview of recent developments in image security is made. The survey highlighting the convergence of FPGA acceleration with software intelligence and AI-driven security mechanisms represents a promising direction for next-generation image protection applications.*

## *Introduction*

Digital images are widely used in digital communication networks, cloud computing, military communication, and IoT applications[38]. A lot of the time, it compromises image security and authentication, and it might risk of image tampering. Traditional Software encryption has strong security but has computational overhead while processing high-resolution and secure video communication. To overcome the challenges, researchers are handshaking with a hardware-software co-design approach, taking an FPGA acceleration facility, applying various modes of hybrid cryp-tography techniques, steganography techniques, watermarking techniques, a chaotic encryption system, and an automated AI-ML-assisted security technique. This survey reviews recent advances in hardware and soft-ware implementation of image security systems and identifies key research trends, challenges, and future directions.

1 School of VLSI Technology IIEST, Shibpur, Howrah, India

* Corresponding Author: poulomighosh23@gmailcom

Section II discusses the literature survey of related work based on FPGA-based image security, hardware–software co-design, medi-cal image security, AI/ML integration, chaotic and hybrid cryptography, watermarking, steganography-based image hiding techniques. Section III provides a comparative analysis and identifies existing research gaps, while Section IV highlights proposed framework for future research direction and section V represents results and discussion of reviewed study. Section VI shows research gaps. Section VII shows future direction. Finally, Section VIII concludes the paper with observations.

## *Literature Survey of Related Works*

Recent progress in image security includes FPGA-based systems, hardware–software co-design, medical image protec-tion, AI and machine learning, chaotic and hybrid cryptography, and information-hiding methods like watermarking and steganography. Megalli and Alexan (2025)[1], El Shabasy et al. (2025)[2], Sarkar et al. (2024)[5], Abbassi et al. (2022)[14], and Hanumanthu et al. (2024)[15] introduced FPGA-based frameworks using chaotic systems, AES, and lightweight cryptography. Other studies have looked at FPGA acceleration, hardware optimization, and secure image pro-cessing[16–35,41,43,47,48].

Lata et al. (2022)[8], Liu and Li (2024)[12], and Madani et al. (2023)[13] did hardware–software co-design by com-bining FPGA acceleration with cryptographic algorithms to boost speed and security. Other research improved scalability, communication, and resource use with collaborative hardware–software systems[18,20,57]. Ahmed et al. (2023)[3] created secure frameworks for medical images using encryption, wa-termarking, and data hiding. Other studies focused on image authentication, secure transfer, and privacy in telemedicine[27,39,52,10,53].

Zhang (2025)[4], Abdullah et al. (2020)[6], and Abbassi et al. (2022)[14] used chaotic and hybrid cryptography to make image encryption stronger by improving confusion and diffusionOther studies used chaotic maps, hyperchaotic systems, Lorenz attractors, and hybrid encryption to boost security and defend against attacks[16,18,21,25,30,31,33,35,47-50,55,56,59,60].

Santoso et al. (2024)[9] pointed out the increasing use of artificial intelligence and machine learning in image authentication and smart security systems. Other studies looked at deep learning for security, intelligent surveillance, anomaly detection, neural image processing, and adaptive protection[32,34,37,43,46,57–59].

Watermarking, steganography, and image-hiding methods are widely used for copyright protection, authentication, and secret communication. Recent research has explored reversible data hiding, secret image sharing, visual cryptography, dig-ital watermarking, and steganography to make information embedding more robust and secure[24,27,31,36,39,40,42,44–46,52,53,61–66]. Overall, studies show a clear move toward combining FPGA accelera-tion, hardware–software co-design, AI and machine learning, chaotic cryptography, and information-hiding to build secure and high-performance image security systems.

## *Comparative AnalysisI.*

**Table 1. Proposed Hardware–Software Co-Design Framework for Image Security with AI–ML Integration.**

| Category | Representative Techniques | Strengths | Limitations |
| --- | --- | --- | --- |
| FPGA Hyperchaotic Encryption | MCNN, Hyperchaotic Systems[1,2,17,21,47,49] | High entropy, strong attack resistance | Increased hardware complexity |
| AES, FPGA Implementations | AES-128, Optimized AES, LILLIPUT Cipher[7,15,22,28] | Standardized security, high throughput | Resource overhead |
| Hardware–Software Co-Design | FPGA + Software Collaboration[8,12,19,20,29] | Flexibility, low latency | Integration complexity |
| Medical Image Security | Watermarking, Data Hiding, Medical Image Encryption[3,10,27,39,52,53,59] | Confidentiality and authenticity | Limited benchmarking |
| AI/ML Security | CNN Accelerators, Facial Recognition, Privacy Protection[9,32,34,37,43,58,59,60] | Adaptive intelligence | Limited encryption integration |
| Chaotic Cryptography | Logistic, Henon, Lorenz and Hybrid Chaotic Maps[4–6,13,14,25,30,33,35,47–51,55,56,61,11] | Large key space, strong randomness | Parameter sensitivity |
| Watermarking & Steganography | LSB, QIM, Neural Watermarking, Secret Image Sharing[24,31,40,42,44–46,54,62–66] | Ownership verification and covert communication | Payload and robustness trade-offs |
| Secure Multimedia Communication | Chaos-Based Video Encryption, IoMT Security, Multimedia Protection[13,18,23,25,29,48] | Real-time performance | Synchronization challenges |

## *Proposed Framework*

## *Results and Discussion of Reviewed Studies*

***Hyperchaotic encryption method on FPGA Implementation:*** Hyperchaotic encryption method on FPGA gives strong security performance when entropy values lies in between from 7.99806–7.9990,showing strong randomness of encrypted output of strong security, NPCR (Number of Pixel Change Rate) values of 99.601–99.6323% indicate strong diffusion means a slight change in input effect throughout the encrypted image, Large key spaces ranging from 2^3987 to 2^5740 is impractical for brute - force attack with moderate throughput ranging from 0.024–0.67 Gbps with low power (0.186 W) consumption.

***AES-Based FPGA Architecture:*** AES-based FPGA architectures have maximum encryption speed achieving throughput values between 4.254 Gbps to 5.52 Gbps and operating frequencies up to 332.34 MHz. Security metrics included an entropy value of 7.99645, NPCR of 99.45%, and UACI(Unified Average Changing Intensity) of 33.274% shows high randomness, maximum pixel change and maximum pixel intensity change of encrypted image. Fault-tolerant designs further achieved 99.539% random fault detection and 99.908% single-bit fault coverage, demonstrating enhanced reliability.

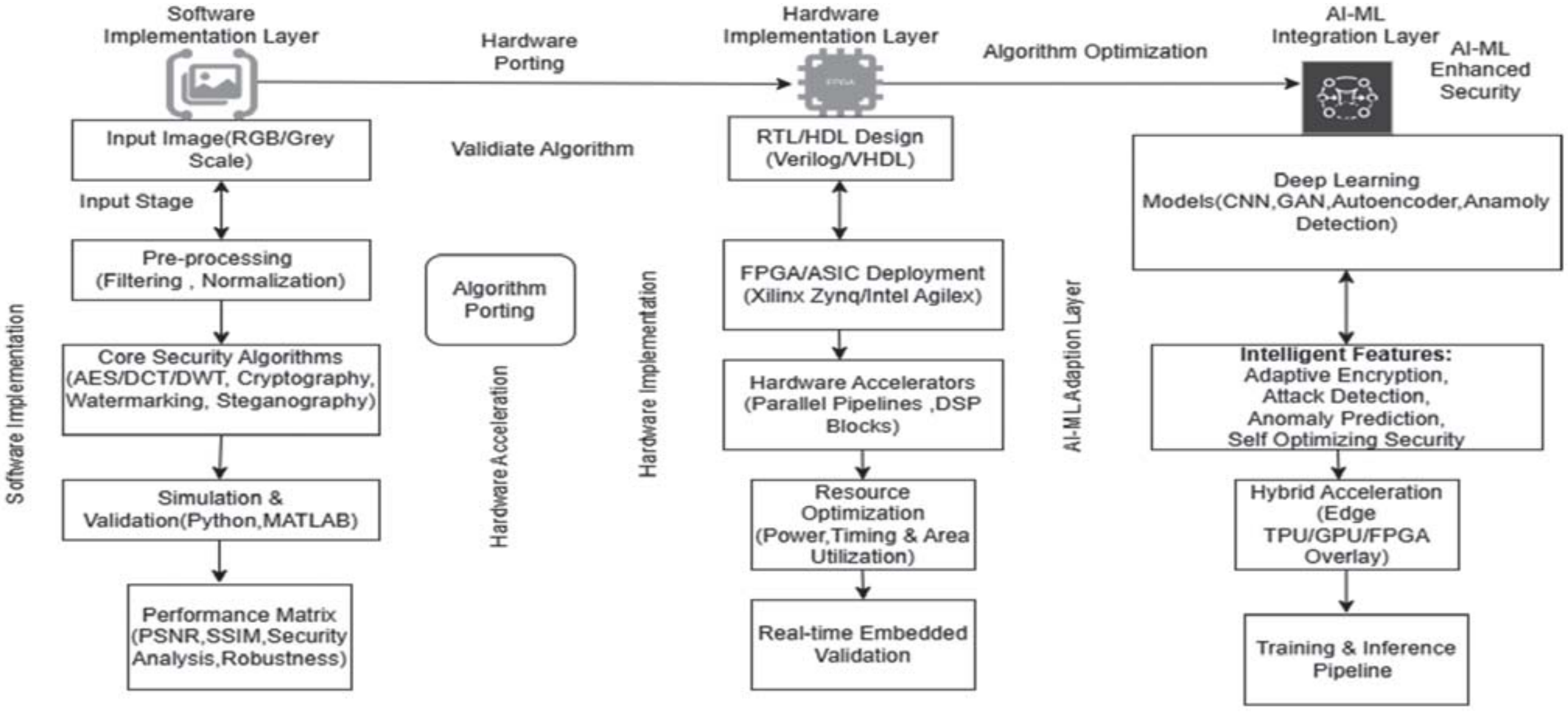

**Fig 1.** Shows the proposed Hardware–Software Co-Design Framework for Image Security with AI–ML Integration.

***Software with Hardware Co-Design Approach:*** Hardware-software combine approaches improve system efficiency by FPGA acceleration, up to 3.4× performance improvement, and reduce latency from 2.57 ms to 0.76 ms. AI-integrated co-design frameworks achieve 8.2x inference acceleration and 2.1x object-detection speedup, showcasing the benefits of heterogeneous computing architectures.

***Medical Images Security:*** Medical image security techniques preserve diagnostic quality with confidentiality. Reported PSNR values were in a range of 40 dB to 86.98 dB and SSIM values were up to 0.9900 indicates lossless or near lossless decryption quality. Reversible data-hiding techniques with payload capacity up to 2.5 bpp FPGA implementation had operating frequency of 252.525 MHz and power consumption of 82-95 mW.

***AI/ML Integrated Security:*** AI/ML-based security systems significantly improved detection, automated and authentication performance. FPGA-accelerated CNN (Convolutional Neural Network) models achieved 1.47× faster execution than ARM Cortex-A9 processors, while privacy-preserving systems operated 190× faster than CPUs with power consumption of only 0.370 W.

***Chaotic Cryptography:*** Chaotic cryptographic methods consistently achieved entropy values of 7.9574–7.9990, NPCR values of 99.5727–100%, and UACI values of 31.555–43.0%. showing strong Encryption. Correlation coefficients were reduced to approximately 0.0001, while key spaces ranged from 2^312 to 2^5740, giving strong resistance against statistical and brute-force attacks.

***Watermarking and Steganography-based Security:*** Watermarking and steganographic approaches reported PSNR values of 35.68–86.98 dB and SSIM values of 0.986–0.9993, indicating high imperceptibility. FPGA-based implementations improved throughput values of 17.76–22.4 Gb/s, while BER(Bit Error Rate) value is 0 and NC(Normalized Correlation) values approached 1.0, ensuring perfect lossless watermark recovery.

***Secure Multimedia Communication:*** Secure communication systems that use multimedia reached NPCR values as high as 99.59% and UACI values close to 33.50%, with key spaces of about 2^288 indicating strong encryption approach free from brute-force attacks. FPGA accelerate encryption rates between 0.49 and 6.15 Gbps, using only 2 to 4% of FPGA LUT resources. This is very efficient for real-time secure transmission.

The reviewed studies demonstrate that FPGA-based implementations with software-developed algorithms, and AI-assisted security mechanisms significantly enhance image security performance. Entropy values of 8.0, NPCR values above 99%, UACI values up to 43%, throughput values up to 22.4 Gb/s, and PSNR values up to 86.98 dB confirm the effectiveness of the current approaches.

However, limited integration of FPGA acceleration with software-developed algorithm and AI/ML intelligence highlights a key research gap, motivating the development of unified real-time image security

## *Research Gaps*

- There is still little integration of FPGA acceleration, AI and machine learning methods, and cryptographic security in a single image security framework.
- Efficient hardware and software co-designs that can optimize security, speed, power use, and resources at the same time are still missing.
- Chaotic and hyperchaotic encryption methods often require a lot of computing power and hardware resources.
- There is not enough support for real-time processing of high-resolution images and multimedia in environments with limited resources.
- Current systems are not robust enough against advanced attacks, such as side-channel, fault-injection, and new cyber threats.
- Better watermarking and steganography methods are needed to balance invisibility, strength, and how much data they can hide.
- There are no standard benchmarks to fairly test and compare different image security methods.

## *Future Direction*

Future research should focus on developing a unified hardware–software image security framework with AI–ML integration that combines FPGA acceleration so that it can achieve high security, real-time processing, low power consumption, efficient resource utilization, automated system and scalability for emerging applications in healthcare, IoT, edge computing, and multimedia networks.

## *Conclusion*

Recent studies demonstrate the effectiveness of FPGA-based security, hardware software co design, and AI/ML approaches in improving image protection. Nevertheless, the limited integration of these technologies represents a significant research gap. Addressing this gap, hardware and software implementation of image security with AI and ML integration facilitates the development of intelligent, secure, and high-performance image protection systems. Such systems can achieve robust security, efficient resource utilization, low power consumption, automated system with high intelligence and real-time operation for image security. ❐